\documentclass[lettersize,journal]{IEEEtran}
\IEEEoverridecommandlockouts
\usepackage{cite}
\usepackage{amsmath,amssymb,amsfonts}
\usepackage{graphicx}
\usepackage{textcomp}
\usepackage{xcolor}
\usepackage{algorithmicx}
\usepackage{xurl}
\usepackage{booktabs}
\usepackage{listings}
 \usepackage{amsthm}
  \newtheorem{definition}{Definition}
  \newtheorem{theorem}{Theorem}
  \newtheorem{corollary}{Corollary}
\usepackage{tikz}
\usepackage{pgfplots}
\usepackage{algorithm}
\usepackage{algpseudocode}
\pgfplotsset{compat=1.18}
\usepackage{hyperref}
\usepackage{cleveref}
\usepackage{multirow}
\usepackage{array}
\usepackage{tabularx}
\usepackage{orcidlink}
\usepackage{enumitem}
\usepackage{ifthen}
\usepackage{tikz}
\usetikzlibrary{arrows.meta}
\usepackage{listings}
\usepackage{caption}
\newcolumntype{Y}{>{\raggedright\arraybackslash}X}

\lstdefinelanguage{PDDL}{
  keywords={define,domain,problem,requirements,types,predicates,functions,
    action,parameters,precondition,effect,objects,init,goal,and,or,not,
    when,increase,decrease,assign,strips,typing,negative-preconditions,
    fluents,numeric-fluents},
  keywordstyle=\color{blue}\bfseries,
  comment=[l]{;},
  commentstyle=\color{gray}\itshape,
  sensitive=true,
}

\def\BibTeX{{\rm B\kern-.05em{\sc i\kern-.025em b}\kern-.08em
    T\kern-.1667em\lower.7ex\hbox{E}\kern-.125emX}}

\usepackage{acronym}

\acrodef{llm}[LLM]{Large Language Model}
\acrodefplural{llm}[LLMs]{Large Language Models}
\acrodef{MDE}[MDE]{Model-Driven Engineering}
\acrodef{rq1}[RQ1]{Research Question 1}
\acrodef{rq2}[RQ2]{Research Question 2}
\acrodef{rq3}[RQ3]{Research Question 3}
\acrodef{rq4}[RQ4]{Research Question 4}

\newboolean{showcomments}
\setboolean{showcomments}{false} 
\ifthenelse{\boolean{showcomments}}
{\newcommand{\nb}[2]{
        \fcolorbox{black}{yellow}{\bfseries\sffamily\scriptsize#1}
        {\sffamily\small$\blacktriangleright$#2$\blacktriangleleft$}
    }
    
}
{\newcommand{\nb}[2]{}
    
}

\newcommand{\cmark}{\ensuremath{\checkmark}}
\newcommand{\xmark}{\ensuremath{\times}}
\newcommand{\pmark}{\ensuremath{\triangle}}

\begin{document}

\title{NiCoRec: Numeric Inter-Model Consistency Recovery via Semantics-Preserving Planning}

\author{Bowen Jiang\orcidlink{0009-0001-8168-0866}, Weixing Zhang\orcidlink{0000-0003-2890-6034}, Jialong Li\orcidlink{0000-0003-4327-1807}, Anne Koziolek\orcidlink{0000-0002-1593-3394}\\

\thanks{Manuscript received Month DD, YYYY; revised Month DD, YYYY.}

\thanks{This work was supported by funding from the pilot program Core Informatics at KIT (KiKIT) of the Helmholtz Association (HGF) and supported by the German Research Foundation (DFG) - SFB 1608 - 501798263.
}

\thanks{Bowen Jiang, Weixing Zhang, and Anne Koziolek are with the Institute of Information Security and Dependability (KASTEL) of Karlsruhe Institute of Technology (KIT), Germany (email: bowen.jiang@kit.edu, weixing.zhang@kit.edu, koziolek@kit.edu).}

\thanks{Jialong Li is with the Waseda Institute for Advanced Study, Waseda University, Japan (email: lijialong@fuji.waseda.jp).}

}

\markboth{Preprint,~Vol.~V, No.~N, Month~YYYY}%
{Jiang \MakeLowercase{\textit{et al.}}: NiCoRec: Numeric Inter-Model Consistency Recovery via Semantics-Preserving Planning}

\maketitle
\bstctlcite{IEEEexample:BSTcontrol}
\begin{abstract}
Software systems are often described by several models, kept in different tools, that must stay consistent, for example, the total mass in a satellite system's design model must not exceed the bound in its requirements model. A broken constraint needs a repair: a short sequence of model operations that restores it. After each operation, however, the tools run their own consistency rules, which can change the values being repaired. We encode repair under these rules as a task for a standard numeric planner, so that the planner decides the repair. We prove that, if the encoding is faithful and the rules' execution order does not matter, the plans are exactly the valid repairs, the cheapest plan gives the cheapest repair, and a task without a plan has no repair. NiCoRec reads the model files with hand-written adapters or a large language model (LLM), writes the planning task with a deterministic encoder or LLM encoders, and replays every plan. On four modelling frameworks, NiCoRec is correct in all 60 repair tasks with adapters and the deterministic encoder and in 98\% with LLM encoders; from raw model files plus the engineer's operations, with three LLMs, it is correct in 87\% with LLM encoders and 81\% with the deterministic encoder, against at most 28\% for LLM-only baselines. The deterministic encoder needs no LLM but new code for new constructs; the LLM encoders handled 16 further semantic features but are limited by output length. In an exploratory comparison, LLMs used as planners returned longer repairs or ignored rule effects.
\end{abstract}


\section{Introduction}
\label{sec:intro}
Software-intensive systems are rarely described by a single artefact. Requirements state what the system must achieve, design models describe how it is built, and catalogues record the parts it uses. Different teams maintain these models in different tools, the models evolve independently, and yet they must stay consistent with each other. In \ac{MDE}, this appears as a collection of heterogeneous models, each conforming to its own metamodel and managed by its own framework, coupled through inter-model consistency constraints~\cite{DBLP:journals/jss/KlareKLWBR21,DBLP:journals/tse/MacedoTC17}. Many of these constraints are \textbf{numeric}. In the satellite case of the MoM 2025 Challenge~\cite{MoMChallenge2025SatelliteConfig}, for example, the total mass computed in the system model must not exceed the 350\,kg required by the requirements model, but after the thruster becomes heavier it is 355\,kg.

To repair the violation, an engineer applies operations such as reducing a component's mass or replacing a thruster with a lighter variant. Frameworks such as Vitruvius~\cite{DBLP:journals/jss/KlareKLWBR21} and VIATRA~\cite{DBLP:conf/icmt/BergmannDHHRUV15} then run \emph{reactive consistency rules} which the framework executes automatically after each change. Some rules only copy a value, for example into the parts catalogue. Others change the repaired value itself: a lighter component may be less reliable, so a rule adds a redundant unit, and the mass goes up again. Engineers therefore need a \textbf{repair plan} that lists their operations and the rules these trigger, in the right order and following the principle of least change~\cite{DBLP:journals/tse/MacedoTC17,macedo2016leastchange}, with as few operations as possible.

\begin{table}[h!tb]
\centering
\caption{Comparison with related repair and planning approaches.}
\label{tab:positioning}
\small
\setlength{\tabcolsep}{4pt}
\resizebox{\columnwidth}{!}{%
\begin{tabular}{lcccccc}
\toprule
Approach & Solver & \multicolumn{2}{c}{Expressiveness} & Seq & RR & Auto \\
\cmidrule(lr){3-4}
 & & Num & Inter & & & \\
\midrule
\textbf{NiCoRec (Ours)} & \textbf{PDDL\,2.1} & \textbf{\cmark} & \textbf{\cmark} & \textbf{\cmark} & \textbf{\cmark} & \textbf{\pmark\ (MDE)} \\
Echo~\cite{DBLP:conf/kbse/MacedoGC13} & SAT (Alloy) & \xmark & \cmark & \pmark & - & \xmark \\
PARMOREL~\cite{DBLP:journals/sosym/BarrigaHRI22} & RL & \xmark & \xmark & \cmark & - & \xmark \\
Puissant~\cite{DBLP:journals/sosym/PuissantSM15} & Regression planner & \xmark & \xmark & \cmark & \xmark & \xmark \\
Wally~\cite{DBLP:journals/ral/WallyVNHSKMW19} & PDDL & \pmark & \xmark & \cmark & - & \xmark \\
VIATRA-DSE~\cite{hegedus2015dse} & Heuristic search & \cmark & \xmark & \cmark & \xmark & \xmark \\
MOMoT~\cite{fleck2016momot} & Metaheuristics & \pmark & \xmark & \cmark & \xmark & \xmark \\
LLM+P~\cite{DBLP:journals/corr/abs-2304-11477} & PDDL & \xmark & - & \cmark & - & \pmark\ (NL) \\
La Malfa~\cite{DBLP:journals/corr/abs-2512-09629} & PDDL & \xmark & - & \cmark & - & \cmark\ (NL) \\
\bottomrule
\end{tabular}%
}
\vspace{2pt}
\begin{minipage}{\columnwidth}
\footnotesize
\emph{Num:} numeric constraints; \emph{Inter:} constraints across models; \emph{Seq:} returns an ordered sequence of operations; \emph{RR:} reactive-rule ordering; \emph{Auto:} automatic construction from MDE artefacts or natural language (NL). \cmark/\xmark/\pmark/``-'' = supported / not supported / partial / not applicable.
\end{minipage}
\end{table}

No existing approach computes such plans (Table~\ref{tab:positioning}). Model-repair tools return a consistent model or add and delete model elements; they do not compute numeric repairs under rules~\cite{DBLP:conf/kbse/MacedoGC13,DBLP:journals/tse/MacedoTC17,DBLP:journals/sosym/BarrigaHRI22}. Planning-based repair resolves structural inconsistencies but does not model the framework's rules~\cite{DBLP:journals/sosym/PuissantSM15}. A large language model (LLM) can read the model files and propose a repair, but LLMs plan unreliably~\cite{valmeekam2023planbench}, and a plan that forgets a rule or contains an extra operation looks as convincing as a correct one.

We treat repair under reactive rules as a planning problem. A planner is a program that searches for the cheapest sequence of actions that reaches a goal, and numeric planners handle quantities such as mass~\cite{fox2003pddl2}. We encode the operations and the rules so that the planner can only return plans that respect the rules, and we prove that, under two conditions stated in Section~\ref{sec:soundness}, its plans are exactly the valid repairs, its cheapest plan is the cheapest repair, and the absence of a plan means that no repair exists. 

Our approach, \textbf{NiCoRec} (Numeric Inter-model Consistency Recovery), builds the planning task from each framework's files, either with hand-written code or with LLMs, and lets the planner decide the repair. Hand-written code needs no LLM but must be written for every file format and kind of rule; LLMs handle unfamiliar formats and rules but may make mistakes.

We evaluate \textbf{NiCoRec} on four \ac{MDE} frameworks with three LLMs, on 216 generated models with chains of rules, and on 16 further semantic features, such as rules with conditions. This paper makes three contributions:
\begin{itemize}[leftmargin=*,itemsep=2pt,topsep=2pt,partopsep=0pt,parsep=0pt]
\item \textbf{Repair as semantics-preserving planning.} A definition of repair plans under reactive rules, an encoding in standard PDDL~2.1, and a proof that every plan is a valid repair, the cheapest plan gives the cheapest repair, and no plan means no repair.
\item \textbf{NiCoRec.} An approach that builds the planning task with hand-written code or LLMs, lets a planner decide the repair, and checks every plan with a verifier.
\item \textbf{Evaluation.} A comparison with LLM-only baselines, an ablation of the encoding and the feedback loop, a comparison of hand-written code and LLMs in both steps of building the planning task (semantic extraction and encoding), and an exploratory comparison with LLMs used as planners.
\end{itemize}

The remainder of the paper is organised as follows. Section~\ref{sec:bg} introduces the background on MDE and planning, Section~\ref{sec:problem} defines the repair problem and its planning encoding, and Section~\ref{sec:approach} presents NiCoRec. Section~\ref{sec:eval} reports the evaluation, Section~\ref{sec:discussion} discusses the results, Section~\ref{sec:threats} covers threats to validity, Section~\ref{sec:related} discusses related work, and Section~\ref{sec:conclusion} concludes.

\section{Background}
\label{sec:bg}

\subsection{Model-Driven Engineering and Inter-Model Consistency}
\label{sec:bg:ensemble}

In \ac{MDE}, a \emph{metamodel} defines the element types, attributes and constraints of a modelling language, and a \emph{model} conforms to its metamodel. A \emph{heterogeneous model collection} is a set of related models that conform to different metamodels and are maintained in different \ac{MDE} frameworks~\cite{stunkel2021comprehensive, stevens2020maintaining}. \emph{Inter-model consistency} requires that the models of a collection jointly satisfy constraints that span them~\cite{lucas2009systematic}. A \emph{numeric inter-model consistency constraint} compares a value computed from attributes of several models with a bound. When a change violates such a constraint, \emph{consistency recovery} looks for a \emph{repair}, a sequence of operations after which the constraint holds again~\cite{DBLP:journals/sosym/PuissantSM15, DBLP:journals/tse/MacedoTC17}.

\subsection{Reactive Rules in MDE Frameworks}
\label{sec:bg:cpr}

Frameworks for multi-model settings, such as VIATRA~\cite{DBLP:conf/icmt/BergmannDHHRUV15}, Vitruvius~\cite{DBLP:journals/jss/KlareKLWBR21}, MetaEdit+~\cite{DBLP:books/daglib/p/KellyLR13} and OpenFlexo~\cite{openflexo}, keep models consistent with \emph{reactive consistency rules}, or \emph{rules} for short. A rule runs automatically after the change that triggers it. Most rules change other models. A \emph{synchronisation rule}, for example, copies a changed value into another model; Vitruvius states such rules in its Reactions language~\cite{DBLP:journals/jss/KlareKLWBR21}. A \emph{validation rule} only reports a problem: in VIATRA, a VQL \emph{@Constraint} pattern flags an element that violates it, without changing any model~\cite{varro2016viatra}.
Rules place two constraints on a repair plan. First, a rule runs only after the change that triggers it, so a plan must not list it earlier; we call this the \textbf{ordering} constraint. Second, a rule that a change triggers must not be left out, and a rule whose result a later step uses must run before the next operation; we call this the \textbf{closure} constraint.

\subsection{Running Example}
\label{sec:example}

We use a satellite configuration from the MoM~2025 Challenge~\cite{MoMChallenge2025SatelliteConfig} as a running example. The collection spans three models over three distinct metamodels: a \emph{system model} that decomposes the satellite into five components with individual masses and derives their sum as the attribute \texttt{total\_mass}; a \emph{parts catalogue} recording the installed hardware; and a \emph{requirements specification} whose constraint \emph{REQ001} records a bound on the \texttt{total\_mass}. The numeric inter-model consistency constraint couples two of these models: the aggregate \texttt{total\_mass}, computed in the system model, must satisfy the threshold in the requirements model. 

\textit{Scenario.}
In the challenge's scenario, the thruster (\texttt{T001}) becomes heavier: $165\,\mathrm{kg}$ instead of $150\,\mathrm{kg}$. With two solar panels (\texttt{SP001A}/\texttt{SP001B}, $75\,\mathrm{kg}$ each) and two antennae (\texttt{ANT001}/\texttt{ANT002}, $20\,\mathrm{kg}$ each), the five components give $\mathit{total\text{-}mass} = 355\,\mathrm{kg}$ in the system model, exceeding \texttt{REQ001}'s bound of $\leq 350\,\mathrm{kg}$ by $5\,\mathrm{kg}$.

\textit{Rules in the example.}
Each solar panel carries a catalogue-sync rule that copies a reduced mass into the parts catalogue, and the thruster carries one that runs when the thruster is replaced. Reducing the thruster and both panels by $2\,\mathrm{kg}$ each brings $\mathit{total\text{-}mass}$ to $349\,\mathrm{kg}$; a repair plan lists these three reductions and the two catalogue-sync rules they trigger.

\subsection{Automated Planning and PDDL~2.1}
\label{sec:bg:planning}

\emph{Automated planning}~\cite{ghallab2004automated} searches for a sequence of actions that leads from an \emph{initial state} to a \emph{goal}. Classical planning describes a state only by true or false facts, called \emph{predicates}, so it cannot represent quantities such as mass. \emph{Numeric planning} adds numeric variables, called \emph{fluents}; actions can increase, decrease or set them, and conditions and goals can compare them. \textbf{PDDL~2.1}~\cite{fox2003pddl2} is the standard language for numeric planning.

A PDDL task has two parts. The \emph{domain} declares the types of objects, the predicates and fluents that describe a state, and the actions:
\begin{lstlisting}[language=PDDL,frame=none,numbers=none]
(:action <name>
  :parameters   (...)
  :precondition <predicates | numeric comparisons>
  :effect       <add/delete predicates | numeric updates>)
\end{lstlisting}
The \emph{problem} lists the concrete objects, the initial state (the \texttt{:init} block) and the goal. An action can be applied only when its precondition holds, and its effect then changes the state. A numeric update $(\texttt{increase}\ \phi\ e)$, $(\texttt{decrease}\ \phi\ e)$ or $(\texttt{assign}\ \phi\ e)$ adds $e$ to the fluent $\phi$, subtracts it, or sets $\phi$ to it; a \emph{conditional effect} $(\texttt{when}\ c\ e)$ applies $e$ only if $c$ holds before the action. A \emph{plan} is a sequence of actions that leads from the initial state to a state that satisfies the goal. \textbf{ENHSP}~\cite{scala2016interval} is a numeric planner for PDDL~2.1; every plan it returns can be executed and reaches the goal.

\section{Problem Definition and Planning Encoding}
\label{sec:problem}

Section~\ref{sec:problem:defs} defines valid and optimal repairs, Section~\ref{sec:encoding} shows how \textbf{NiCoRec} writes a repair task in PDDL~2.1, and Section~\ref{sec:soundness} states when the plans of this task are exactly the valid repairs. The technical conventions, the precise encoding and the complete proofs are in the supplementary material.

\subsection{Repair Model}
\label{sec:problem:defs}

\noindent We describe the models of a collection by their numeric attributes, such as a component's mass, which we call \emph{fluents}; a \emph{state} $\sigma$ assigns a value to every fluent. A \emph{condition} is a Boolean combination of comparisons between arithmetic expressions over fluents and constants. The \emph{consistency constraint} $g$ is a condition over fluents, typically of several models. In the running example, the component masses and the total mass are fluents, and $g$ is $\mathit{total\text{-}mass} \leq 350$, with the bound taken from the requirements model.

\begin{definition}[Operation]
\label{def:operation}
\label{def:ensemble}
An \emph{atomic operation} $a$ is a change of one model element, and of the totals that depend on it, that the engineer admits for repair, such as reducing a component's mass. It has an \emph{applicability condition} $\mathit{pre}(a)$, an \emph{effect} $\delta(a)$, which is a set of updates $\phi \mathrel{:}= t$ or $\phi \mathrel{+}= t$ on fluents $\phi$, each optionally under a condition, and an \emph{application limit} $u(a) \geq 1$. The engineer also gives the pairs of operations that \emph{exclude} each other.
\end{definition}

\begin{definition}[Reactive Rule]
\label{def:cpr}
A \emph{reactive rule} $r$ is executed by the framework itself after a change. It has a \emph{trigger} $\mathit{trigger}(r)$, a set of operations and rules; a \emph{guard} $\gamma(r)$, a condition that is true by default; and an \emph{effect} $\delta(r)$, a set of updates, which is empty for a validation rule. A \emph{step} applies an operation or executes a rule; it \emph{triggers} $r$ if its operation or rule belongs to $\mathit{trigger}(r)$. A rule with a guard other than the default is \emph{guarded}. A step \emph{activates} $r$ if it triggers $r$, $\gamma(r)$ holds after the step, and, for a guarded $r$, no earlier step of the run or plan has activated $r$. Rules trigger each other without cycles. A rule is \emph{deferrable} if it has no guard, triggers no rule, and is either a validation rule or a \emph{synchronisation rule} $y := x$ whose \emph{synchronised value} $y$ neither $g$ nor any other step reads or writes. Every other rule is \emph{immediate}.
\end{definition}

\noindent An immediate rule, such as one that adds a redundant unit, must run after its trigger and before the next operation, as in the framework, because a later step may read what it changes. For example, if a rule adds $1$ to $y$ and the next operation sets $y := 0$, deferring the rule leaves $y = 1$ instead of $0$. Synchronisation rules, such as the catalogue sync, and validation rules, such as VIATRA's RAM check, are deferrable: they change nothing that another step reads, so they may run any time after their trigger, and one execution covers all earlier triggers.

\begin{definition}[Repair Problem]
\label{def:repair}
\label{def:recovery}
The models start in a state $\sigma_0$ that violates $g$. A \emph{repair} $\alpha$ is a sequence of atomic operations. Its \emph{framework run} applies the operations in turn from $\sigma_0$ and, after each, executes the rules it activates and, recursively, the rules these activate. The repair is \emph{valid} if every operation is applicable when applied, no operation exceeds its limit, no two excluding operations both appear, and the final state satisfies $g$. The engineer chooses a \emph{cost} $c(\alpha)$ that adds a fixed non-negative weight per operation; a valid repair is \emph{optimal} if no valid repair costs less. The \emph{repair problem} asks for a valid plan of an optimal repair or for the answer that no valid repair exists. Our evaluation uses $c(\alpha) = |\alpha|$, whose minimum is $k^*$.
\end{definition}

\noindent Definition~\ref{def:repair} assumes that the framework behaves as follows, as the frameworks in our benchmarks do:
\begin{itemize}[leftmargin=*,itemsep=1pt,topsep=2pt]
\item After each operation, the framework executes every rule that the operation activates, once per activation, before the next operation.
\item The framework checks a rule's guard once, right after the triggering step, and never cancels the rule later. A guarded rule executes at most once; it models a one-off decision such as adding a redundant unit.
\item An operation triggers its rules every time it is applied, even if it leaves all values unchanged.
\end{itemize}
If an operation activates several rules, the framework executes them in its own order, and the result could depend on that order; Section~\ref{sec:soundness} states when it does not. A repair lists only the engineer's operations. A \emph{repair plan} also lists the rules that the framework executes, so that the engineer can see what the framework will do.

\begin{definition}[Valid Repair Plan]
\label{def:problem}
A \emph{repair plan} $\pi$ is a sequence of steps, and $\alpha(\pi)$ is its sequence of operations. Along $\pi$, the \emph{pending activations} form a multiset, in which a rule may occur several times: each step adds one activation of every rule it activates, and an execution of $r$ removes one activation of $r$, or all of them if $r$ is deferrable. The plan is \emph{valid} if
\begin{itemize}[leftmargin=*,itemsep=1pt,topsep=2pt]
\item every operation is applicable when applied and $\alpha(\pi)$ respects the limits and exclusions;
\item the final state satisfies $g$;
\item \emph{ordering}: every rule execution removes a pending activation;
\item \emph{closure}: no activation is pending at the end, and none of an immediate rule is pending when an operation is applied.
\end{itemize}
\end{definition}

\begin{table}[t]
\centering
\caption{Four repair plans for the running example. ``Reduce'' lowers a mass by 2\,kg, and ``sync'' is a panel's catalogue-sync rule. }
\label{tab:planexample}
\footnotesize
\setlength{\tabcolsep}{4pt}
\begin{tabularx}{\columnwidth}{@{}l Y l@{}}
\toprule
 & Plan & Verdict \\
\midrule
1 & reduce~\texttt{SP001A}, sync~\texttt{SP001A}, reduce~\texttt{SP001B}, sync~\texttt{SP001B}, reduce~\texttt{T001} & valid \\
2 & reduce~\texttt{SP001A}, reduce~\texttt{SP001B}, reduce~\texttt{T001}, sync~\texttt{SP001A}, sync~\texttt{SP001B} & valid \\
3 & reduce~\texttt{SP001A}, sync~\texttt{SP001A}, reduce~\texttt{SP001B}, reduce~\texttt{T001} & no: closure \\
4 & sync~\texttt{SP001A}, reduce~\texttt{SP001A}, reduce~\texttt{SP001B}, sync~\texttt{SP001B}, reduce~\texttt{T001} & no: ordering \\
\bottomrule
\end{tabularx}
\end{table}

\noindent Table~\ref{tab:planexample} applies the definition to the running example.

\subsection{Encoding as a PDDL~2.1 Task}
\label{sec:encoding}
\label{sec:problem:pddl}

\textbf{NiCoRec} writes a repair task as a PDDL~2.1 task in three parts (Table~\ref{tab:mde-pddl}). The \textbf{models and operations} translate directly (Table~\ref{tab:mde-pddl}, top). The \textbf{rules} cannot be translated as plain actions: the planner could then execute a rule before its trigger, or skip it to save steps. The encoding therefore records a \textbf{pending activation} whenever a step activates a rule; the rule's action requires a pending activation and removes it, which gives ordering, and the goal requires that no activation is pending at the end, which gives closure. The \textbf{cost} becomes a counter that every operation increases and that the planner minimises. PDDL~2.1 has no operator for some updates, such as cutting a value off at a bound. We write each as a few conditional effects, one per case. Effects computed by a black box, such as an external simulation, cannot be encoded this way.

Listings~\ref{lst:atomic-encoding} and~\ref{lst:rule-encoding} show the running example. The catalogue-sync rule, being deferrable, has a \emph{closure marker} that is true while nothing is pending: reducing \texttt{SP001A} makes it false, and the rule's action requires it false and makes it true again.

\begin{table}[t]
\centering
\caption{How \textbf{NiCoRec} encodes a repair task in PDDL~2.1.}
\label{tab:mde-pddl}
\footnotesize
\setlength{\tabcolsep}{3pt}
\renewcommand{\arraystretch}{1.12}
\begin{tabular}{@{}p{0.27\columnwidth}p{0.69\columnwidth}@{}}
\toprule
Element & Encoding \\
\midrule
\multicolumn{2}{@{}l}{\textit{Models and operations}} \\
Elements, fluents, $\sigma_0$ & objects, \texttt{:functions}, \texttt{:init} \\
Constraint $g$ & part of the goal \\
Operation $a$ & action with precondition $\mathit{pre}(a)$ and effect $\delta(a)$; a counter of uses checks the limit $u(a)$, and a \emph{trigger marker} records that $a$ was applied, for the exclusions \\
\midrule
\multicolumn{2}{@{}l}{\textit{Rules}} \\
Activation & the triggering step records a \emph{pending activation}: it raises a counter or, for a guarded or deferrable rule, makes its closure marker false \\
Ordering & the rule's action requires a pending activation and removes it \\
Closure & goal: nothing is pending at the end; for an immediate rule, nothing may be pending when an operation is applied \\
Guard & checked right after the triggering step \\
Rule chain & the rule's action activates the rules it triggers \\
Deferrable synchronisation rule & no effect in the task; the verifier performs the synchronisation \\
\midrule
\multicolumn{2}{@{}l}{\textit{Cost}} \\
$c(\alpha) = |\alpha|$ & every operation increases \texttt{n-ops}, which the planner minimises \\
\bottomrule
\end{tabular}
\end{table}

\begin{lstlisting}[language=PDDL,label={lst:atomic-encoding},caption={An operation: it sets its trigger marker and activates the catalogue-sync rule.},escapeinside={(*@}{@*)}]
(:action reduce-panel-SP001A
  :parameters ()
  :precondition (not (reduce-panel-SP001A-applied))
  :effect (and
    (reduce-panel-SP001A-applied)          ; trigger marker
    (not (catalogue-sync-SP001A-closed))   ; activates the rule
    (decrease (mass-kg SP001A) 2.0)
    (decrease (total-mass SatAlphaV1) 2.0)
    (increase (n-ops) 1)))                 ; cost
\end{lstlisting}

\begin{lstlisting}[language=PDDL,label={lst:rule-encoding},caption={A deferrable rule: it requires a pending activation and removes it. Closure markers start true; all other markers start false.},escapeinside={(*@}{@*)}]
(:action catalogue-sync-SP001A
  :parameters ()
  :precondition (and
    (reduce-panel-SP001A-applied)          ; trigger marker
    (not (catalogue-sync-SP001A-closed)))  ; activation pending
  :effect (catalogue-sync-SP001A-closed))  ; discharged
\end{lstlisting}

\subsection{Correctness of the Encoding}
\label{sec:soundness}
\label{sec:chains}

The plans of the encoded task are exactly the valid repair plans under two conditions:
\begin{itemize}[leftmargin=*,itemsep=1pt,topsep=2pt]
\item \emph{Faithfulness}: the encoder writes the task as Table~\ref{tab:mde-pddl} prescribes. Precisely, the task it produces has the same plans, costs and final values as the encoding $C(T)$ of the repair task $T$ of Definition~\ref{def:repair}, which the supplementary material defines.
\item \emph{Order independence}: after any operation, every order of executing the activated rules, including rules that these rules activate, executes the same rules equally often and reaches the same state, except for synchronised values. 
\end{itemize}
\begin{theorem}[Soundness]
\label{thm:sound}
Under both conditions, every plan $\pi$ of the encoded task, read as a sequence of steps, satisfies:
(i) $\pi$ is a valid repair plan (this needs only faithfulness);
(ii) $\alpha(\pi)$ is a valid repair;
(iii) $\pi$ ends in the same state as the framework run of $\alpha(\pi)$, except for synchronised values;
(iv) after each operation, $\pi$ executes the same immediate rules, with multiplicity, as the framework run.
\end{theorem}

\noindent\emph{Proof idea.} Deferring a deferrable rule changes nothing that a later step reads, so after each operation and its immediate rules the plan and the framework run agree on every fluent except synchronised values, and the goal ensures that every activation is executed.

\begin{theorem}[Completeness]
\label{thm:complete}
Under faithfulness, for every valid repair $\alpha$ the encoded task has a plan $\pi$ with $\alpha(\pi) = \alpha$.
\end{theorem}

\noindent\emph{Proof idea.} The framework run of $\alpha$, written as a sequence of steps, is a plan: every rule action finds the pending activation it needs, and nothing is pending at the end.

\begin{corollary}[Optimality and infeasibility]
\label{cor:optimal}
Let the cost add a non-negative weight per operation, as $c(\alpha) = |\alpha|$ does, and let $C(T)$ add the same weights to its cost counter. Under both conditions, a plan of minimum cost gives an optimal repair; under faithfulness, if the encoded task has no plan, no valid repair exists.
\end{corollary}

\noindent\emph{Proof.} Rule actions cost nothing, so a plan costs as much as its operations $\alpha(\pi)$. By Theorem~\ref{thm:sound}, $\alpha(\pi)$ is valid. By Theorem~\ref{thm:complete}, every valid repair is $\alpha(\pi')$ for a plan $\pi'$ of the same cost, so no valid repair costs less, and if the task has no plan, no valid repair exists. Operations have application limits and rules trigger each other without cycles, so the task has finitely many reachable states, and a complete search decides whether a plan exists.

\section{The NiCoRec Pipeline}
\label{sec:approach}

\subsection{Architectural Overview}
\label{sec:approach:overview}

\begin{figure*}[tb]
\includegraphics[width=\linewidth]{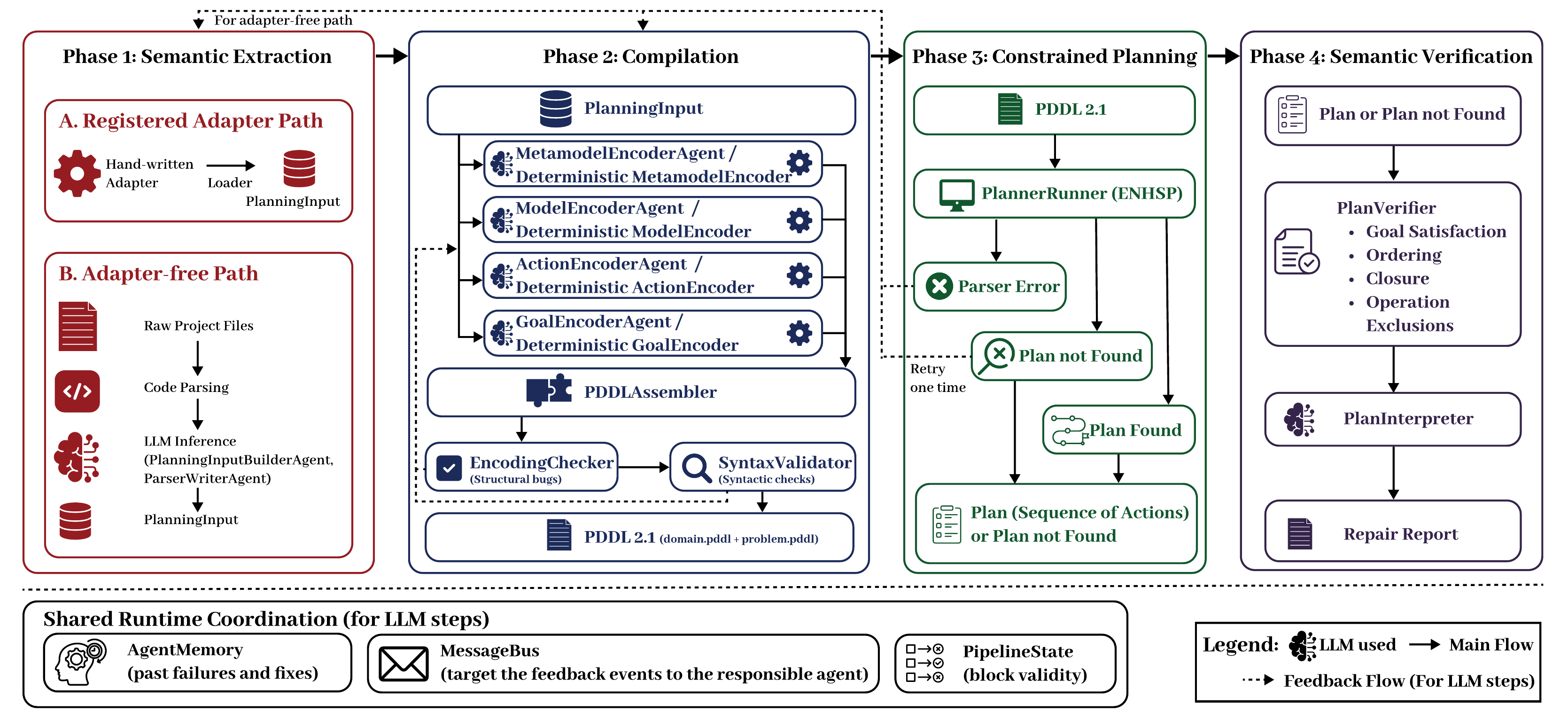}
\caption{Overview of the \textbf{NiCoRec} Pipeline.}
\label{fig:draw}
\end{figure*}

NiCoRec turns MDE artefacts, the engineer's admissible operations and a numeric constraint into an executable repair plan in four phases (Figure~\ref{fig:draw}). \emph{Semantic extraction} reads the artefacts and builds a \emph{PlanningInput}, the repair task of Definition~\ref{def:recovery}. \emph{Compilation} writes the \emph{PlanningInput} as a PDDL~2.1 task with the markers and closure goals of Section~\ref{sec:encoding}. \emph{Constrained planning} runs ENHSP on that task. \emph{Semantic verification} replays the returned plan on the \emph{PlanningInput} and reports a verdict.
\begin{table}[t]
\centering
\caption{The phases of \textbf{NiCoRec} and their options.}
\label{tab:phases}
\footnotesize
\renewcommand{\arraystretch}{1.15}
\begin{tabularx}{\columnwidth}{@{}lYc@{}}
\toprule
Phase & Option & LLM \\
\midrule
\multirow{2}{*}{\shortstack[l]{Semantic\\extraction}} & hand-written adapter (\emph{registered path}) & no \\
 & inference from raw artefacts (\emph{adapter-free path}) & yes \\
\midrule
\multirow{2}{*}{Compilation} & deterministic encoder & no \\
 & LLM encoders & yes \\
\midrule
Constrained planning & ENHSP & no \\
\midrule
\multirow{2}{*}{\shortstack[l]{Semantic\\verification}} & verifier (verdict) & no \\
 & PlanInterpreter (explanation in the report) & yes \\
\bottomrule
\end{tabularx}
\end{table}
Table~\ref{tab:phases} lists the options in each phase and which of them use an LLM. Semantic extraction and compilation each offer one option with, and one without an LLM, and the options combine freely. Planning and the verdict never use an LLM, so a hand-written adapter and the deterministic encoder compute and verify a repair without any LLM.

Three shared mechanisms support the LLM steps (bottom of Figure~\ref{fig:draw}). When a phase fails, \emph{MessageBus} routes the error message to the module that produced the faulty part. \emph{PipelineState} keeps the other parts, so only that part is regenerated. 
\emph{AgentMemory} records the errors of earlier runs and the fixes.

\subsection{Semantic Extraction}
\label{sec:approach:extract}

Semantic extraction builds the \emph{PlanningInput} from the artefacts along one of two paths. On the \emph{registered path}, a hand-written adapter reads them; on the \emph{adapter-free path}, an LLM infers the \emph{PlanningInput} from the raw artefacts. Frameworks store the same kind of information in different formats: metamodels in Ecore, FML or GOPRR, instances in XMI, JSON or OWL, and rules in Reactions, FML or VQL.
On both paths, the admissible operations come from the engineer: which components may be swapped, by which models, how much a redesign saves, how often an operation may be applied, and which operations exclude each other. The registered adapter contains them, and the adapter-free path takes them as a list from the engineer. Everything else is extracted from the artefacts.

The \textit{registered path} suits a framework whose artefact formats are stable. An engineer writes an adapter once, and a loader selects it from a registry. The adapter returns the \emph{PlanningInput} directly: model elements and their attributes, the atomic operations with their numeric effects, the reactive rules with their triggers and effects, and the goal. Two authors with experience in developing MDE frameworks reviewed each adapter against its source artefacts.

The \textit{adapter-free path} suits an unfamiliar framework. Structured formats such as Ecore and XMI are parsed by code. An LLM (\emph{PlanningInputBuilderAgent}) then answers three questions: what the metamodel and the model instances are; which classes and attributes play which role, such as container, component, total and per-component attribute; and which reactive rules the rule files define. For a file format that no parser handles, an LLM (\emph{ParserWriterAgent}) writes a small Python parser and repairs it until it runs.

\subsection{Compilation}
\label{sec:approach:compile}
Compilation writes the \emph{PlanningInput} as a PDDL~2.1 task with one of two encoders. The \emph{deterministic encoder} builds the task by code; the \emph{LLM encoders} let an LLM write it. Both write the task in four parts: the types, predicates and numeric fluents; the initial state; the actions; and the goal. Each part has its own module (\emph{MetamodelEncoderAgent}, \emph{ModelEncoderAgent}, \emph{ActionEncoderAgent} and \emph{GoalEncoderAgent}) with a deterministic and an LLM mode, and \emph{PDDLAssembler} joins the four parts. The action encoder adds the trigger markers, closure markers and counters of Section~\ref{sec:encoding} to every action.

The guarantees of Section~\ref{sec:soundness} hold for any faithful encoder, so the choice of encoder does not change them. Both encoders differ from the precise encoding only in details that do not change the plans.

The \textit{deterministic encoder} implements a fixed set of constructs: constant increments, guards that compare an attribute with a constant, application limits, exclusions, rule chains, synchronisation and validation rules, and goals that bound attributes by constants. Each new construct needs new code. Before encoding, it checks that it implements every field of the \emph{PlanningInput} and can match every trigger to an operation or rule. If it cannot, it reports what it cannot handle, and the run ends without a plan.

The \textit{LLM encoders} implement no construct in code, so a new construct needs no new code, but an LLM may encode it wrongly. Each receives the \emph{PlanningInput}, the parts that the earlier encoders have written, so that it uses the same names, and a prompt that explains the fields of the \emph{PlanningInput} and the encoding of Section~\ref{sec:encoding}. Splitting the task into four parts keeps each LLM output short and lets the pipeline regenerate only the part that contains an error.

Two deterministic checkers (\emph{EncodingChecker} and \emph{SyntaxValidator}) catch errors before ENHSP runs: errors that ENHSP would accept although they make the task wrong, and errors that it would reject with an unhelpful message. Examples are a type that is declared as its own ancestor, an effect that refers to an undeclared variable, an action that changes a component but not the total it belongs to, unbalanced parentheses, and names that are not declared.

\subsection{Constrained Planning and Feedback}
\label{sec:approach:planning}

\noindent \emph{PlannerRunner} calls ENHSP, which returns one of three results: a plan, a parse error, or no plan. A plan goes on to verification. A parse error or a failed check is sent back to the encoder of the faulty part, which regenerates that part with the error message. The encoder stops retrying when it returns the same text twice in a row, and a run ends after a fixed limit of eight rounds (in each round, every module acts once). When ENHSP finds no plan, the pipeline encodes the task once more, and on the adapter-free path also re-runs extraction, since a wrongly inferred \emph{PlanningInput} is as likely a cause as a wrong encoding. If the second attempt also finds no plan, the run ends without a plan.

\subsection{Semantic Verification of Returned Repair Plans}
\label{sec:approach:verify}

Semantic verification checks each plan that ENHSP returns and gives a verdict: valid or invalid. The theorems of Section~\ref{sec:soundness} hold only for a faithful encoding, and an encoder, LLM or deterministic, can make mistakes. The verifier therefore executes the plan step by step on the \emph{PlanningInput} and checks every condition of Definition~\ref{def:problem}. It checks validity only: it cannot show that a plan is minimal or that no repair exists. For example, if an encoder leaves out an operation, the planner returns the cheapest plan of the incomplete task; this plan is valid but may be longer than the cheapest repair. Our evaluation therefore also checks minimality and infeasibility against ground truth (Section~\ref{sec:eval:setup}). Finally, \emph{PlanInterpreter} turns the plan and the verdict into a repair report, in which an LLM explains the steps.

The verdict refers to the \emph{PlanningInput}, so it carries over to the real models only on the registered path, whose adapter was reviewed. On the adapter-free path, the LLM may have inferred a wrong \emph{PlanningInput}, so our evaluation scores every plan against the registered one (Section~\ref{sec:eval:setup}).

\section{Evaluation}
\label{sec:eval}

\subsection{Research Questions}
\label{sec:eval:rqs}

We evaluate \textbf{NiCoRec} along three research questions:
\begin{itemize}[leftmargin=*,itemsep=2pt,topsep=2pt,partopsep=0pt,parsep=0pt]
\item \textbf{RQ1. Effectiveness:} How often does \textbf{NiCoRec} return a correct and minimal repair plan on real \ac{MDE} frameworks, compared with LLM-only baselines given the same input?
\item \textbf{RQ2. Ablation:} How much do the pending activation, closure goals and feedback loop contribute to correct repairs?
\item \textbf{RQ3. Deterministic vs. LLM encoders:} What are the trade-offs between a deterministic encoder and LLM encoders in expressiveness and scalability?
\end{itemize}

Outside the research questions, in Section~\ref{sec:explore}, we also add an \textbf{exploratory comparison} of the planner with LLMs used as planners given the same \emph{PlanningInput}.

\subsection{Benchmarks}
\label{sec:eval:bench}

We use three benchmarks, each for a different purpose:
\begin{itemize}[leftmargin=*,itemsep=1pt,topsep=2pt]
\item The \textit{real frameworks} (RQ1, RQ2) show whether \textbf{NiCoRec} repairs the artefacts of real \ac{MDE} frameworks and which parts of the encoding matter.
\item The \textit{generated models} (RQ3 scalability, exploratory comparison) test scalability: they vary the model size and the length of rule chains that change the repaired value.
\item The \textit{semantic features} (RQ3 expressiveness) test expressiveness: they add constructs beyond constant increments, such as assignments, conditions and guarded rules.
\end{itemize}

On the real frameworks, we run both extraction paths with both encoders; the ablation omits only the deterministic encoder on the adapter-free path, and RQ1 also runs the LLM-only baselines. The other two benchmarks use the registered path only, so that differences come from the encoder or the planner, not from extraction.

The \textbf{real frameworks} are four. Three come from the MoM 2025 Challenge~\cite{MoMChallenge2025SatelliteConfig}: Vitruvius~\cite{DBLP:journals/jss/KlareKLWBR21}, OpenFlexo~\cite{openflexo} and MetaEdit+~\cite{DBLP:books/daglib/p/KellyLR13} each implement the satellite case of Section~\ref{sec:example}. The fourth, the CPS Demonstrator~\cite{ViatraCpsBenchmarkRepository} of VIATRA~\cite{DBLP:conf/icmt/BergmannDHHRUV15}, has no repair task of its own; we pose the task of reducing a system's total RAM below a threshold. Table~\ref{tab:frameworks} compares the four frameworks. Both paths receive the same operations list: reductions, swaps and removals, with application limits and exclusions. In Vitruvius, the rule that updates the catalogue after a mass change also updates the total mass. This update is immediate, so we include it in the effect of the operation. Each cell combines one framework, one of three bounds and one of five seeds, which perturb the attribute values. This gives 60 cells per LLM; four of them have no solution. 

The \textbf{generated models} are needed because the real frameworks have fixed sizes and at most one rule per operation, and large industrial models with numeric constraints and reactive rules are not publicly available (Section~\ref{sec:threats}). 
A parametric generator produces satellite models in the artefact formats of the Vitruvius case, whose components have mass, cost and reliability. Each component can be swapped once for a lighter variant, which lowers mass and reliability and raises cost, and hardened once, which raises reliability and cost. Rules add mass in rule chains of up to three levels: a component whose reliability drops below 90 receives a redundant unit, a subsystem with two redundant units needs a bracket, and two brackets need a reinforcement. The order of operations therefore matters: hardening before swapping, for example, avoids a redundant unit. The constraint bounds total mass and cost. We vary the number of components (8, 16 or 32), the number of rule levels (none to three) and $k^*$ (6, 7 or 8), with three seeds each. Every instance has a twin that adds two catalogue-sync rules. This gives 216 instances with up to 64 operations and 51 rules.

The \textbf{semantic features} benchmark adds 16 features beyond constant increments, plus a base feature with the RQ1 semantics, all built on the Vitruvius satellite model. Following the feature model of model transformation approaches by Czarnecki and Helsen~\cite{czarnecki2006feature}, we group them into four kinds: (1) \emph{Computations}. State-dependent effects, such as assignments in ATL~\cite{jouault2008atl} and Vitruvius Reactions~\cite{DBLP:journals/jss/KlareKLWBR21}: assignments from the catalogue, multiplicative changes, truncation at a bound, and integer and rounded-down removal. Derived attributes, such as EMF query-based features~\cite{rath2012derived}: totals recomputed only after mass changes or only for some components, deactivation, and moves between configurations. (2) \emph{Application conditions}, such as in Henshin~\cite{arendt2010henshin}: an operation allowed only after another, or only on a heaviest component. (3) \emph{Conditional scheduling}, such as guarded rules in ATL: a one-off rule guarded by a maximum, and a branching rule that adds $+3$ or $-1$\,kg. (4) \emph{Constraints} in goals, such as in OCL~\cite{omg2014ocl}: a per-component bound, a ratio, and a disjunction over a maximum.

Like a unit test, each instance adds a single feature to the base model. We do not test combinations of features or more complex operations, such as operations that change several models at once; we leave them to future work. Each feature has five instances, 85 in total.

All three benchmarks satisfy order independence (Section~\ref{sec:soundness}), and together they cover each assumption of Section~\ref{sec:problem}.

\begin{table*}[t]
\centering
\caption{The four real frameworks.}
\label{tab:frameworks}
\small
\setlength{\tabcolsep}{4pt}
\begin{tabular}{lllll}
\toprule
Framework & Origin & Metamodelling substrate & Instance format & Reactive-rule mechanism \\
\midrule
Vitruvius~\cite{jutz2025modeling, VitruviusMoM2025ChallengeRepository}         & MoM Challenge 2025  & EMF/Ecore              & JSON, OWL, CSV & Reactions DSL (\emph{.reactions}) \\
OpenFlexo~\cite{hnaini2025openflexo, OpenFlexoMoM2025ChallengeRepository}         & MoM Challenge 2025  & FML & JSON, OWL, CSV & FML synchronisation \\
MetaEdit+~\cite{tolvanen2025domain, MetaEditSatelliteConfig2025}                 & MoM Challenge 2025  & GOPRR                  & JSON, OWL, CSV & MERL generators \\
VIATRA~\cite{ViatraCpsBenchmarkRepository}                  & Eclipse VIATRA CPS  & EMF/Ecore   & XMI (CPS)            & VQL, rules in Xtend \\
\bottomrule
\end{tabular}
\end{table*}

\subsection{LLMs, Baselines and Planner}
\label{sec:eval:llms}

We compare \textbf{NiCoRec} with three LLM-only baselines and, in the exploratory comparison, with three ways of using an LLM as the planner. All of them use the same three LLMs, and \textbf{NiCoRec} uses ENHSP as the planner. The LLMs are \textbf{GPT-6.2 Sol}~\cite{gpt}, \textbf{Claude Haiku~5.5}~\cite{claude} and \textbf{Qwen3.8-Flash}~\cite{qwen} (through the Qwen Cloud API), called \textbf{GPT}, \textbf{Claude} and \textbf{Qwen} in the rest of the paper, all with medium reasoning effort. 
GPT and Claude do not accept a temperature, and for Qwen we keep the default of 1.0, so their outputs vary between runs; we run each method once per instance. 

Three \textbf{LLM-only baselines} receive the same input as \textbf{NiCoRec}: the raw artefacts, the engineer's operation list and the goal. \textbf{Direct-LLM} answers with a plan: the operations and the rule executions that the framework performs. \textbf{Single-PDDL} writes the whole planning task, which ENHSP then solves with \textbf{NiCoRec}'s settings; its prompt also gives the basic encoding scheme. \textbf{Single-PDDL+CoT} adds chain-of-thought (CoT) prompting~\cite{wei2022cot} and may fix ENHSP's parse errors for up to three rounds. We present their results in RQ1 (Section~\ref{sec:rq1}).

Three \textbf{LLMs used as planners} receive \textbf{NiCoRec}'s \emph{PlanningInput} as text. \textbf{PI Direct} (PI: \emph{PlanningInput}) answers with the plan. \textbf{PI Feedback} adds \textbf{NiCoRec}'s verifier, which returns its findings for up to three retries. \textbf{PoT} (Program-of-Thought)~\cite{chen2023pot} writes a Python program that computes the plan. We present their results in the exploratory comparison (Section~\ref{sec:explore}).

For planning, ENHSP first runs an optimal search (configuration \texttt{opt-hrmax}), which, for a faithful encoding, guarantees a plan with the fewest atomic operations (Corollary~\ref{cor:optimal}). It runs for up to 10\,h. If this search does not finish, ENHSP runs faster searches (greedy best-first, breadth-first and A$^*$ with inadmissible heuristics), which return a valid plan that may contain extra operations.

\subsection{Scoring and Statistics}
\label{sec:eval:setup}

We report semantic correctness (SC), which requires a plan to be both valid and minimal. Every returned plan is replayed on the ground-truth \emph{PlanningInput}, which is the registered adapter's for the real frameworks and the generator's for the other two benchmarks. 
A plan for a solvable instance is correct if it is valid in the sense of Definition~\ref{def:problem} and has exactly $k^*$ atomic operations. For an unsolvable instance, returning no plan counts as correct; this affects at most the four unsolvable cells of each method and LLM. The minima $k^*$ come from independent oracles: an exact enumeration for the real frameworks, which agrees with ENHSP's optimal search on all 56 solvable cells, and a dynamic program for the generated models, checked against brute force on small instances. For the semantic features, a simulator of the modelled tool written by the authors executes rules immediately after their trigger and gives $k^*$ and the verdicts. A second evaluator, written by an LLM in a separate context from a natural-language description of the features only, reproduces all 85 values of $k^*$ and all 255 verdicts.

We distinguish four kinds of failure. A \emph{silent error} is a returned plan that is not valid, or any plan for an unsolvable instance. We report one kind of invalid plan separately. A \emph{late-listed} plan is correct except that it lists an immediate rule after a later operation. It misstates when the framework executes the rule, but the repair that the engineer applies is valid and minimal. Like a silent error, a late-listed plan shows that the encoded task of that run was not faithful. A \emph{non-minimal} plan is valid but longer than $k^*$, and a \emph{detectable} failure returns no plan. 

To compare two methods on the same instances, we report the paired difference in SC with a 95\% confidence interval and apply the exact two-sided McNemar test, which uses only the instances where exactly one of the two is correct. Intervals for single proportions are Wilson intervals. The confirmatory tests are the nine pairs of RQ1, with Holm's correction: each encoder against the best LLM-only baseline, and the two encoders against each other, per LLM. The comparisons with LLMs used as planners (Section~\ref{sec:explore}) are exploratory and reported without correction; RQ2 and RQ3 are reported descriptively.

\subsection{RQ1: Effectiveness}
\label{sec:rq1}

Table~\ref{tab:e1} reports SC per framework and path, and Table~\ref{tab:e3} compares all configurations of \textbf{NiCoRec} with the LLM-only baselines.

On the \textit{registered path}, \textbf{NiCoRec} starts from a given \emph{PlanningInput}, so this path measures encoding and planning only. With the \textit{deterministic encoder}, it solves all 60 cells (95\% CI [0.94, 1.00]), including the four unsolvable ones, for which it returns no plan. With the \textit{LLM encoders}, it solves 176 of 180 (98\%): GPT and Claude all 60, and Qwen 56, with three detectable failures and one silent error.

On the \textit{adapter-free path}, the LLM also infers the \emph{PlanningInput}, so this path adds extraction. With the \textit{LLM encoders}, \textbf{NiCoRec} solves 156 of 180 cells (87\%). Of the 24 failures, 12 are detectable, 7 are non-minimal plans, mostly after the optimal search fell back to a faster search. The other 5 are silent errors: in four, the inferred \emph{PlanningInput} lacked a rule, and in one, it attached the operations' effects to the wrong model elements. With the \textit{deterministic encoder}, which encodes the \emph{PlanningInput} that each LLM inferred, it solves 146 (81\%). Of the 34 failures, 26 are detectable, 19 of them inputs that the encoder rejects, mostly rule triggers written in a compact form; 6 are non-minimal plans and 2 are silent errors. Per-LLM 95\% CIs range from [0.52, 0.76] to [0.86, 0.98]. No difference between the two encoders is significant (deterministic minus LLM encoders: $+0.02$, $-0.10$ and $-0.08$; Holm $p \ge 0.32$), but the intervals allow differences of up to 0.21.

\begin{table}[t]
\centering
\caption{RQ1: SC per framework and path. Det.: deterministic encoder; adapter-free cells: LLM encoders / Det.}
\label{tab:e1}
\scriptsize
\setlength{\tabcolsep}{0.5pt}
\renewcommand{\arraystretch}{1.05}
\begin{tabular*}{\columnwidth}{@{\extracolsep{\fill}}lccccccccc@{}}
\toprule
& \multicolumn{5}{c}{Registered} & \multicolumn{4}{c}{Adapter-free (LLM / Det.)} \\
\cmidrule(lr){2-6}\cmidrule(lr){7-10}
Framework & Det. & GPT & Claude & Qwen & \shortstack{LLM total\\[-1pt]{\tiny (max=45)}} & GPT & Claude & Qwen & \shortstack{Total\\[-1pt]{\tiny (max=45)}} \\
\midrule
Vitruvius & 15 & 15 & 15 & 14 & 44 & 13/14 & 15/15 & 14/14 & 42/43 \\
OpenFlexo & 15 & 15 & 15 & 13 & 43 & 14/15 & 13/14 & 14/14 & 41/43 \\
MetaEdit+ & 15 & 15 & 15 & 14 & 44 & 15/14 & 13/14 & 10/9 & 38/37 \\
VIATRA    & 15 & 15 & 15 & 15 & 45 & 14/14 & 15/7 & 6/2 & 35/23 \\
\midrule
\textbf{Total} & \textbf{60} & \textbf{60} & \textbf{60} & \textbf{56} & \textbf{176} & \textbf{56/57} & \textbf{56/50} & \textbf{44/39} & \textbf{156/146} \\
 & (100\%) & & & & (98\%) & & & & (87\%/81\%) \\
\bottomrule
\end{tabular*}
\end{table}

\begin{table}[t]
\centering
\caption{RQ1: \textbf{NiCoRec} vs. LLM-only baselines. Registered Det.: one run, independent of the LLM.}
\label{tab:e3}
\scriptsize
\setlength{\tabcolsep}{0.5pt}
\renewcommand{\arraystretch}{1.02}
\begin{tabular*}{\columnwidth}{@{\extracolsep{\fill}}lrrrr@{}}
\toprule
Approach & GPT & Claude & Qwen & \shortstack{Total\\[-1pt]{\tiny (max=180)}} \\
\midrule
\multicolumn{5}{@{}l}{\textit{Same input: raw artefacts and operation list}} \\
\textbf{NiCoRec} adapter-free, LLM enc. & \textbf{56 (93\%)} & \textbf{56 (93\%)} & \textbf{44 (73\%)} & \textbf{156 (87\%)} \\
\textbf{NiCoRec} adapter-free, Det. enc. & \textbf{57 (95\%)} & \textbf{50 (83\%)} & \textbf{39 (65\%)} & \textbf{146 (81\%)} \\
Direct-LLM & 17 (28\%) & 9 (15\%) & 15 (25\%) & 41 (23\%) \\
Single-PDDL & 7 (12\%) & 9 (15\%) & 4 (7\%) & 20 (11\%) \\
Single-PDDL+CoT & 8 (13\%) & 9 (15\%) & 12 (20\%) & 29 (16\%) \\
\midrule
\multicolumn{5}{@{}l}{\textit{Reference: with a hand-written adapter}} \\
\textbf{NiCoRec} registered, LLM enc. & 60 (100\%) & 60 (100\%) & 56 (93\%) & 176 (98\%) \\
\textbf{NiCoRec} registered, Det. enc. & \multicolumn{3}{c}{60 (100\%)} & 60 (100\%) \\
\bottomrule
\end{tabular*}
\end{table}

With the same raw input, the best LLM-only baseline per LLM solves only 17, 9 and 15 of 60 cells (GPT, Claude, Qwen; for Claude all three baselines solve 9, and we test against Direct-LLM). \textbf{NiCoRec} is ahead by 0.48 to 0.78 with the LLM encoders and by 0.40 to 0.68 with the deterministic encoder (paired differences; all 95\% CIs above 0.24; Holm $p \le 1.3\cdot10^{-5}$). With the LLM encoders, only \textbf{NiCoRec} is correct in 40, 48 and 30 cells, and only the baseline in one each. The baselines also fail differently: Direct-LLM fails mostly silently, with plans that omit rule executions (18--25 cells per LLM) or miss the goal (12--23), and Single-PDDL mostly detectably, with a task ENHSP cannot solve (up to 50 cells), which CoT does not fix.

\medskip\noindent\fbox{\begin{minipage}{\dimexpr\columnwidth-2\fboxsep-2\fboxrule\relax}\small
\textbf{Answer to RQ1.} Without any LLM, with an adapter and the deterministic encoder, \textbf{NiCoRec} is correct in all 60 cells; with the LLM encoders, in 98\%. From raw artefacts plus the engineer's operation list, it is correct in 87\% with the LLM encoders and 81\% with the deterministic encoder, against at most 28\% for an LLM-only baseline. Its failures are mostly detectable (5 and 2 silent errors), whereas most Direct-LLM failures are silent.
\end{minipage}}\medskip

\subsection{RQ2: Ablation}
\label{sec:rq2}

We ablate the encoding on the real frameworks by removing one component at a time. \emph{No Closure} drops the closure goals. \emph{No Activation} removes the pending activations, so a rule's action no longer requires one. \emph{No Feedback} disables the feedback loop (Section~\ref{sec:approach:planning}), so each part is encoded once. Table~\ref{tab:rq3-ablation} reports SC out of 60 cells, with the change from the full pipeline in parentheses.

\begin{table}[t]
\centering
\caption{RQ2: ablation of the encoding.}
\label{tab:rq3-ablation}
\small
\setlength{\tabcolsep}{1pt}
\renewcommand{\arraystretch}{1.02}
\begin{tabular*}{\columnwidth}{@{\extracolsep{\fill}}llrrrr@{}}
\toprule
Path & Model & Full & no Activ. & no Clos. & no Feedb. \\
\midrule
\multirow{4}{*}{registered}
& GPT   & \textbf{60} & 41 ($-$19) & 9 ($-$51) & 60 (0) \\
& Claude & \textbf{60} & 37 ($-$23) & 10 ($-$50) & 54 ($-$6) \\
& Qwen   & \textbf{56} & 34 ($-$22) & 8 ($-$48) & 53 ($-$3) \\
& Det.   & \textbf{60} & 27 ($-$33) & 10 ($-$50) & n/a \\
\cmidrule(l){2-6}
\multirow{3}{*}{adapter-free}
& GPT   & \textbf{56} & 21 ($-$35) & 13 ($-$43) & 44 ($-$12) \\
& Claude & \textbf{56} & 22 ($-$34) & 9 ($-$47) & 29 ($-$27) \\
& Qwen   & \textbf{44} & 29 ($-$15) & 9 ($-$35) & 42 ($-$2) \\
\bottomrule
\end{tabular*}
\end{table}

Removing the closure goals costs the most, and about equally with every encoder: SC falls to 8--10 of 60 on the registered path and to 9--13 on the adapter-free path. Asked for the fewest operations, the planner leaves out the rule executions, because nothing requires them, and the plans are silent errors.

Removing the pending activations lets the planner place rule executions before their trigger, which again gives silent errors. On the registered path, the three LLMs lose 19--23 cells and the deterministic encoder 33. On the adapter-free path, the LLMs differ: GPT and Claude lose 35 and 34 cells, whereas Qwen loses 15 and still solves more cells (29) than GPT (21) and Claude (22).

The feedback loop matters most for Claude, which loses 6 cells without it on the registered path and 27 on the adapter-free path, where errors in the inferred \emph{PlanningInput} must also be corrected. GPT loses 0 and 12 cells, and Qwen 3 and 2.

\medskip\noindent\fbox{\begin{minipage}{\dimexpr\columnwidth-2\fboxsep-2\fboxrule\relax}\small
\textbf{Answer to RQ2.} The pending activations and the closure goals are both needed for correct repairs: removing the closure goals or the pending activations costs 15--51 of 60 cells with every LLM and 50 and 33 cells with the deterministic encoder. Feedback matters mainly on the adapter-free path (up to 27 cells).
\end{minipage}}\medskip

\subsection{RQ3: Deterministic vs.\ LLM Encoders}
\label{sec:rq3}

\noindent We compare the two encoders on the registered path, first on the semantic features for expressiveness and then on the generated models for scalability.

The semantic features test expressiveness (Table~\ref{tab:rq5}). The LLM encoders' prompt has a section on writing expressions in PDDL, such as an attribute set to the sum of others, which is included whenever an input contains expressions. With the LLM encoders, \textbf{NiCoRec} solves 85, 84 and 80 of the 85 instances. Of the six failures, two are silent errors, three are non-minimal plans, and one is late-listed. The deterministic encoder implements the constructs of the real frameworks. It rejects the feature instances and reports the fields it does not implement; supporting these features and their combinations would need new code.

\begin{table}[t]
\centering
\caption{RQ3: semantic features solved per group (share, silent errors); Det.: \cmark\ implemented, \xmark\ not.}
\label{tab:rq5}
\footnotesize
\setlength{\tabcolsep}{2pt}
\begin{tabular*}{\columnwidth}{@{\extracolsep{\fill}}lcccccc@{}}
\toprule
Group & Feat. & Inst. & GPT & Claude & Qwen & Det. \\
\midrule
Base (RQ1) & 1 & 5 & 5 & 5 & 5 & \cmark \\
Comp.: state-dependent & 5 & 25 & 25 & 25 & 21 & \xmark \\
Comp.: derived attributes & 4 & 20 & 20 & 19 & 20 & \xmark \\
Application cond. & 2 & 10 & 10 & 10 & 10 & \xmark \\
Cond. scheduling & 2 & 10 & 10 & 10 & 9 & \xmark \\
Constraints & 3 & 15 & 15 & 15 & 15 & \xmark \\
\midrule
\textbf{Total} & \textbf{17} & \textbf{85} & \textbf{85} & \textbf{84} & \textbf{80} & \\
 & & & (100\%, 0) & (99\%, 1) & (94\%, 1) & \\
\bottomrule
\end{tabular*}
\end{table}

The generated models test scalability (Table~\ref{tab:e2}, 18 instances per entry, nine of them twins with catalogue-sync rules). With the LLM encoders, \textbf{NiCoRec} solves 180, 176 and 117 of the 216 instances. GPT and Claude solve almost all instances up to 16 components, and at 32 components with at most one rule level, but almost none at 32 components with two or three rule levels; Qwen reaches this boundary already at 16 components with two rule levels. Of the 36, 40 and 99 failures, 35, 36 and 87 are detectable: the run stops before planning because the action encoder never emits a complete action block. Each action must require that no activation of an immediate rule is pending, so the block grows with the number of operations times the number of immediate rules, up to 3{,}072 conditions over 112 actions at 32 components with two rule levels. GPT declines and offers a generating script, Claude is truncated at its 64{,}000-token output limit, and Qwen is cut by the provider. The other failures are 4 non-minimal plans, 11 late-listed plans and 2 silent errors.

\begin{table}[t]
\centering
\caption{RQ3: SC on the generated models by encoder, number of components and rule levels; bold: all solved.}
\label{tab:e2}
\footnotesize
\setlength{\tabcolsep}{3pt}
\begin{tabular*}{\columnwidth}{@{\extracolsep{\fill}}llcccc@{}}
\toprule
& & \multicolumn{4}{c}{Rule levels} \\
\cmidrule(l){3-6}
Encoder & Comp. & 0 & 1 & 2 & 3 \\
\midrule
\multirow{3}{*}{GPT} & 8 & \textbf{18 (100\%)} & \textbf{18 (100\%)} & \textbf{18 (100\%)} & \textbf{18 (100\%)} \\
 & 16 & \textbf{18 (100\%)} & \textbf{18 (100\%)} & \textbf{18 (100\%)} & \textbf{18 (100\%)} \\
 & 32 & \textbf{18 (100\%)} & 17 (94\%) & 1 (6\%) & 0 (0\%) \\
\midrule
\multirow{3}{*}{Claude} & 8 & \textbf{18 (100\%)} & 17 (94\%) & \textbf{18 (100\%)} & \textbf{18 (100\%)} \\
 & 16 & \textbf{18 (100\%)} & \textbf{18 (100\%)} & 16 (89\%) & \textbf{18 (100\%)} \\
 & 32 & \textbf{18 (100\%)} & 17 (94\%) & 0 (0\%) & 0 (0\%) \\
\midrule
\multirow{3}{*}{Qwen} & 8 & \textbf{18 (100\%)} & 14 (78\%) & 14 (78\%) & 14 (78\%) \\
 & 16 & \textbf{18 (100\%)} & 17 (94\%) & 3 (17\%) & 1 (6\%) \\
 & 32 & \textbf{18 (100\%)} & 0 (0\%) & 0 (0\%) & 0 (0\%) \\
\midrule
\multirow{3}{*}{Det.} & 8 & \textbf{18 (100\%)} & \textbf{18 (100\%)} & \textbf{18 (100\%)} & \textbf{18 (100\%)} \\
 & 16 & \textbf{18 (100\%)} & \textbf{18 (100\%)} & \textbf{18 (100\%)} & \textbf{18 (100\%)} \\
 & 32 & \textbf{18 (100\%)} & 17 (94\%) & 16 (89\%) & \textbf{18 (100\%)} \\
\bottomrule
\end{tabular*}
\end{table}

The deterministic encoder builds the same task without an LLM. Under the same planner limits, it solves 213 of the 216 instances, including 34 of the 36 at 32 components with two or three rule levels, and returns no silent errors. The optimal search finished in 198 instances; in the other 18, all with 32 components, ENHSP's faster search returned a plan, which had one extra operation in three of them. These three non-minimal plans are its only failures. The boundary of the LLM encoders therefore lies in the size of the encoding that an LLM must emit; the planner reaches its own limit only at the largest instances.

\medskip\noindent\fbox{\begin{minipage}{\dimexpr\columnwidth-2\fboxsep-2\fboxrule\relax}\small
\textbf{Answer to RQ3.} In expressiveness, the LLM encoders take in all 16 further semantic features (85, 84 and 80 of 85 instances), whereas the deterministic encoder would need new code for them. In scalability, the deterministic encoder solves 213 of the 216 generated instances, whereas the LLM encoders stop without a plan once the encoding exceeds what an LLM can emit (180, 176 and 117). The deterministic encoder returns no silent errors on either benchmark; the LLM encoders four.
\end{minipage}}\medskip

\subsection{Exploratory Comparison: LLMs Used as Planners}
\label{sec:explore}

\noindent To see what the planner contributes once the \emph{PlanningInput} exists, we give the \emph{PlanningInput} of each generated model to the three LLMs used as planners (Section~\ref{sec:eval:llms}) and compare their plans with those of \textbf{NiCoRec} on the registered path (Section~\ref{sec:rq3}). Table~\ref{tab:rq4} gives the correct plans, with silent errors in parentheses.

\begin{table}[t]
\centering
\caption{Exploratory comparison: correct plans (silent errors) on the 216 generated instances. Det.: deterministic encoder.}
\label{tab:rq4}
\footnotesize
\setlength{\tabcolsep}{3pt}
\begin{tabular*}{\columnwidth}{@{\extracolsep{\fill}}lccc@{}}
\toprule
Method & GPT & Claude & Qwen \\
\midrule
\textbf{NiCoRec}, Det. & \multicolumn{3}{c}{\textbf{213} (0)} \\
\textbf{NiCoRec}, LLM enc. & \textbf{180} (0) & \textbf{176} (0) & \textbf{117} (2) \\
PI Direct & 138 (3) & 77 (109) & 66 (86) \\
PI Feedback & 137 (0) & 121 (0) & 119 (0) \\
PoT & 139 (1) & 73 (118) & 74 (109) \\
\bottomrule
\end{tabular*}
\end{table}

With the LLM encoders, \textbf{NiCoRec} solves 41--103 more instances than the LLMs used as planners (McNemar $p \le 1.7\cdot10^{-7}$ for all six pairs; only \textbf{NiCoRec} is correct in 52--107 instances, only the LLM used as planner in 3--15). With the deterministic encoder, it solves 213 of 216 with no silent errors.

Rule chains make the difference. Without rule levels, the LLMs used as planners solve 39--52 of 54 instances; with one to three rule levels, only 7--30 of 54 per level. At the largest size, the picture reverses. On the 36 instances with 32 components and two or three rule levels, where \textbf{NiCoRec} with the LLM encoders stops without a plan, GPT as planner solves 10 of them, or 11 with PI Feedback, and Claude and Qwen as planners solve 2--7.

The LLMs used as planners fail in different ways. GPT as planner mostly returns non-minimal plans (75 and 76 of 216 with PI Direct and PoT), usually with one extra operation; counting valid plans of any length, it returns 213 and 215 against 181 for \textbf{NiCoRec}. For GPT, \textbf{NiCoRec}'s advantage is therefore minimality. Claude and Qwen as planners mostly return silent errors (86--118 per method); in 72--102 of them, the plan would reach the goal only if no rule executed.

PI Feedback, which returns the verifier's findings to the LLM, removes all silent errors but not the extra operations: 78, 95 and 63 of its plans are non-minimal, because the verifier checks validity, not minimality. It solves 137, 121 and 119 instances. For GPT and Claude, \textbf{NiCoRec} remains ahead (McNemar $p \le 1.1\cdot10^{-7}$). For Qwen, both solve about as many (117 and 119; $p = 0.90$) but in different places: \textbf{NiCoRec} solves more where Qwen can emit the encoding (113 against 87 of 126 instances), and PI Feedback where it cannot (32 against 4 of 90); this partition is post hoc.

\section{Discussion}
\label{sec:discussion}

\noindent \textbf{The choice of encoder is a trade-off.} Since the guarantees do not depend on the encoder (Section~\ref{sec:approach:compile}), the choice depends on cost and expressiveness. The deterministic encoder suits models whose constructs it already implements, as in our real frameworks and generated models. It needs no LLM, has no output limit, and can check before encoding whether it supports a \emph{PlanningInput}. However, every new construct needs new code, such as an expression parser or the expansion of aggregates, and on inferred input it rejects notations it cannot read (RQ1). The LLM encoders suit models with new constructs. They handled all 16 semantic features of RQ3 without new encoding code, but they make encoding errors and are limited in output length. New constructs are likely in practice, because the rule languages of the real frameworks are general: Vitruvius Reactions run arbitrary Xtend code, and VQL patterns compute derived values. We did not measure which encoder takes less effort to extend.

\textbf{NiCoRec rarely returns a wrong plan without notice.} With the LLM encoders, it returns 5 silent errors and 12 late-listed plans in 1{,}083 runs on the registered path of the three benchmarks; on the generated models, it returns 2 silent errors in 648 runs, against 4, 227 and 195 for GPT, Claude and Qwen as planners (Section~\ref{sec:explore}). The deterministic encoder returns no silent errors on the generated models and 2 on the adapter-free path. Most silent errors come from extraction, not from encoding: four of the five on the adapter-free path in RQ1 come from a rule that the LLM left out while reading the artefacts. The other failures are less serious. A detectable failure returns no plan, so the engineer knows to step in, and a non-minimal plan is still valid, only longer than necessary.

\textbf{NiCoRec costs more tokens and time than an LLM-only baseline.} Per cell of the real frameworks, the registered path uses on average 96k, 45k and 38k input tokens and 4k, 14k and 18k output tokens (GPT, Claude, Qwen), and the adapter-free path 42k, 45k and 47k input and 7k, 19k and 25k output tokens; Direct-LLM uses at most 10k input and 6k output tokens. A cell takes 81--343\,s, against at most 83\,s for Direct-LLM. GPT's registered average is inflated by the four unsolvable cells, which take many retries before the run ends without a plan; without them, GPT uses 45k input tokens per cell. On the largest generated models, the optimal search alone can take hours.

\section{Threats to Validity}
\label{sec:threats}

\indent\textit{Internal validity.} Each instance is run once with LLMs whose outputs vary between runs (Section~\ref{sec:eval:llms}), so our intervals reflect the sampling of instances. The deterministic encoder's results on the registered path do not vary. 
The MoM artefacts are public and may be part of the LLMs' training data. 

\textit{External validity.} First, the registered adapters that serve as ground truth were written by the authors. For Vitruvius and VIATRA frameworks, we confirmed them by replays in the real tools (the 11 solvable Vitruvius cells and all 15 VIATRA cells). The replication package includes these replays. For OpenFlexo and MetaEdit+, which run only as desktop tools without a scriptable interface (MetaEdit+ also requires a commercial licence), we checked them by review only. Second, benchmark diversity is limited: the four real frameworks implement two repair scenarios, the satellite mass budget and the CPS RAM budget, which come from one community challenge and one demonstrator, not from industrial deployments. We found no further public case with a numeric constraint across models, reactive rules and accessible MDE artefacts: the MoM 2026 Challenge reuses the same satellite system, Capella and SysML~v2 offer tools and individual case studies but no such benchmark, and bidirectional-transformation benchmarks such as Families-to-Persons~\cite{anjorin2020bxbenchmark} cover only structural consistency. The generated models and the semantic-feature instances come from parametric instance generators that also serialise their artefacts, and each semantic-feature instance exercises one feature, not combinations of features. Third, all evaluated constraints are numeric thresholds; structural consistency, such as reference integrity, is outside our evaluation. 
Fourth, all experiments use ENHSP. Other planners, SMT solvers or a dedicated search could solve the same repair task if they encode the same pending activations and closure, possibly with different coverage and performance.
Fifth, the engineer provides the admissible operations on both paths, and we did not measure this effort.

\textit{Construct validity.} Theorem~\ref{thm:sound} (ii)--(iv) and the optimality part of Corollary~\ref{cor:optimal} assume order-independent rules, which hold in all our benchmarks (Section~\ref{sec:eval:bench}). For frameworks with order-dependent rules, the encoding would also have to fix the framework's rule order. Frameworks that propagate several operations at once, or evaluate guards later, violate the assumptions of Section~\ref{sec:problem:defs}. Minimality is guaranteed only when the optimal search finishes within the time limit; otherwise ENHSP's faster searches may return longer plans, which SC counts as failures. 

\section{Related Work}
\label{sec:related}

\subsection{Multi-Model Consistency and Repair}
\label{sec:related:restoration}
\label{sec:related:repair}
Bidirectional transformations specify a consistency relation between two models and how to restore it after a change~\cite{czarnecki2009bx}; Stevens~\cite{stevens2020maintaining} and St\"unkel et al.~\cite{stunkel2021comprehensive} extend consistency to networks of models. Frameworks such as Vitruvius~\cite{DBLP:journals/jss/KlareKLWBR21} and VIATRA~\cite{DBLP:conf/icmt/BergmannDHHRUV15,varro2016viatra} restore consistency with reactive rules. Model repair approaches derive repair actions from violated constraints~\cite{nentwich2003repair}, compute repair trees of alternative fixes~\cite{reder2012repairtrees}, generate repairs at scale~\cite{marchezan2023repairs}, preserve the engineer's change~\cite{taentzer2017changepreserving}, or learn repair sequences with reinforcement learning~\cite{DBLP:journals/sosym/BarrigaHRI22}. Solver-based tools such as Echo~\cite{DBLP:conf/kbse/MacedoGC13} return consistent models at minimal edit distance or with a minimal number of user-defined edit operations, and least-change restoration has been studied for bidirectional transformations~\cite{macedo2016leastchange}; Macedo et al.~\cite{DBLP:journals/tse/MacedoTC17} classify these approaches. \textbf{NiCoRec} takes the framework's rules as given and differs in three ways: its constraints compare arithmetic terms over real-valued attributes of several models, its plans list the rule executions as explicit steps, and it minimises a fixed weight per operation. 

\subsection{Search and Planning}
\label{sec:related:planning}
\label{sec:related:formalisms}
Design-space exploration~\cite{hegedus2015dse} and search-based model transformation~\cite{fleck2016momot} search for sequences of transformation-rule applications that reach goal constraints. Puissant et al.~\cite{DBLP:journals/sosym/PuissantSM15} resolve structural inconsistencies in UML models with automated regression planning, and Wally et al.~\cite{DBLP:journals/ral/WallyVNHSKMW19} generate production operation plans from ISA-95 models with PDDL. \textbf{NiCoRec} adds numeric constraints across models, reactive rules as plan steps, and minimality from an optimal planner. 

Other formalisms could express the same task. SMT solvers handle real-valued arithmetic, but bounded model checking unrolls the task over a horizon and copies the variables for every step, whereas a planning task states each action once and runs on any PDDL~2.1 planner. Among planning languages, PDDL3 trajectory constraints~\cite{gerevini2009pddl3} express orderings between conditions but cannot count activations without auxiliary counters, and PDDL+ events~\cite{fox2006modelling} fire like activated rules but do not appear in the plan.

\subsection{LLMs for Planning and MDE}
\label{sec:related:llm}
LLMs have been applied to a range of MDE tasks~\cite{zhang2027large, DBLP:journals/sosym/RoccoRSNR25}. Prompted directly, GPT-4 solves about 34\% of Blocksworld instances~\cite{valmeekam2023planbench}, which motivates pairing an LLM with an external planner: LLM+P~\cite{DBLP:journals/corr/abs-2304-11477} translates a task description into a PDDL problem for a hand-written domain, and Guan et al.~\cite{guan2023worldmodels} let an LLM write PDDL that a planner solves, La Malfa et al.~\cite{DBLP:journals/corr/abs-2512-09629} let LLM agents write PDDL and correct it with feedback from planners and validators, and LLM-Modulo frameworks~\cite{kambhampati2024llmmodulo} pair LLMs with external verifiers. \textbf{NiCoRec} follows this division of labour, but starts from metamodels, model instances and reactive rules instead of natural language, and its PDDL task must preserve the semantics of the framework's rules.

\section{Conclusion}
\label{sec:conclusion}
\textbf{NiCoRec} repairs violations of numeric constraints across models in frameworks that execute reactive consistency rules. It encodes the repair task in PDDL~2.1 so that, under two stated conditions, a numeric planner returns exactly the valid repairs, the cheapest plan is the cheapest repair, and no plan means no repair. The planner always decides the repair; the deterministic encoder or the LLM encoders only write the planning task.

On four real frameworks, \textbf{NiCoRec} was correct in all 60 cells without any LLM, and in 87\% from raw artefacts with the LLM encoders, against at most 28\% for LLM-only baselines. The encoding of the rules is essential, and the two encoders form a trade-off: the LLM encoders handle more constructs, whereas the deterministic encoder scales to larger models.

Future work includes slicing models before encoding to scale to industrial models, more compact encodings, and combinations of semantic features.

\section*{Data Availability}

The replication package is available at \url{https://doi.org/10.5281/zenodo.20924324}.

\section*{Acknowledgment}
We used Claude Opus 5.5 (Anthropic) to help revise the text of all sections and to assist with coding. The authors made all design and implementation decisions and designed, ran and checked all experiments.

\bibliographystyle{IEEEtran}
\bibliography{bibliography}

\end{document}


\title{Supplementary Material for ``NiCoRec: Numeric Inter-Model Consistency Recovery''\\Precise Encoding and Complete Proofs}
\maketitle

\noindent This document gives the precise encoding $C(T)$ of a repair task and the complete proofs of Theorems~1 and~2 of the paper. Definitions and theorems carry the numbers they have in the paper, so that each can be checked against it.

\section{Definitions and Conditions}
\begin{definition}[Operation]
An \emph{atomic operation} $a$ is a change of one model element, and of the totals that depend on it, that the engineer admits for repair, such as reducing a component's mass. It has an \emph{applicability condition} $\mathit{pre}(a)$, an \emph{effect} $\delta(a)$, which is a set of updates $\phi \mathrel{:}= t$ or $\phi \mathrel{+}= t$ on fluents $\phi$, each optionally under a condition, and an \emph{application limit} $u(a) \geq 1$. The engineer also gives the pairs of operations that \emph{exclude} each other.
\end{definition}

\begin{definition}[Reactive Rule]
A \emph{reactive rule} $r$ is executed by the framework itself after a change. It has a \emph{trigger} $\mathit{trigger}(r)$, a set of operations and rules; a \emph{guard} $\gamma(r)$, a condition that is true by default; and an \emph{effect} $\delta(r)$, a set of updates, which is empty for a validation rule. A \emph{step} applies an operation or executes a rule; it \emph{triggers} $r$ if its operation or rule belongs to $\mathit{trigger}(r)$. A rule with a guard other than the default is \emph{guarded}. A step \emph{activates} $r$ if it triggers $r$, $\gamma(r)$ holds after the step, and, for a guarded $r$, no earlier step of the run or plan has activated $r$. Rules trigger each other without cycles. A rule is \emph{deferrable} if it has no guard, triggers no rule, and is either a validation rule or a \emph{synchronisation rule} $y := x$ whose \emph{synchronised value} $y$ neither $g$ nor any other step reads or writes. Every other rule is \emph{immediate}.
\end{definition}

\begin{definition}[Repair Problem]
The models start in a state $\sigma_0$ that violates $g$. A \emph{repair} $\alpha$ is a sequence of atomic operations. Its \emph{framework run} applies the operations in turn from $\sigma_0$ and, after each, executes the rules it activates and, recursively, the rules these activate. The repair is \emph{valid} if every operation is applicable when applied, no operation exceeds its limit, no two excluding operations both appear, and the final state satisfies $g$. The engineer chooses a \emph{cost} $c(\alpha)$ that adds a fixed non-negative weight per operation; a valid repair is \emph{optimal} if no valid repair costs less. The \emph{repair problem} asks for a valid repair plan (Definition~\ref{def:valid-repair-plan}) whose repair is optimal, or for the answer that no valid repair exists. Our evaluation uses $c(\alpha) = |\alpha|$, whose minimum is $k^*$.
\end{definition}

\begin{definition}[Valid Repair Plan]
\label{def:valid-repair-plan}
A \emph{repair plan} $\pi$ is a sequence of steps, and $\alpha(\pi)$ is its sequence of operations. Along $\pi$, the \emph{pending activations} form a multiset: each step adds one activation of every rule it activates, and an execution of $r$ removes one activation of $r$, or all of them if $r$ is deferrable. The plan is \emph{valid} if
\begin{itemize}[leftmargin=*,itemsep=1pt,topsep=2pt]
\item every operation is applicable when applied and $\alpha(\pi)$ respects the limits and exclusions;
\item the final state satisfies $g$;
\item \emph{ordering}: every rule execution removes a pending activation;
\item \emph{closure}: no activation is pending at the end, and none of an immediate rule is pending when an operation is applied.
\end{itemize}
\end{definition}

\noindent The framework run reflects three assumptions about the framework, which hold for the frameworks we study:
\begin{itemize}[leftmargin=*,itemsep=1pt,topsep=2pt]
\item it executes the rules after each operation, once per activation, in its own order, which defines the framework run when several orders are possible;
\item it evaluates a guard when the triggering step completes and never withdraws a recorded activation, and a guarded rule executes at most once, as for a one-off design decision such as adding a redundant unit;
\item an operation triggers its rules whenever it is applied, even if a conditional update leaves the values unchanged.
\end{itemize}

\noindent The two conditions of the theorems are:
\begin{itemize}[leftmargin=*,itemsep=1pt,topsep=2pt]
\item \emph{faithfulness}: the PDDL task that the encoders (Section~IV of the paper) produce from a \emph{PlanningInput} $T$ has the same plans as $C(T)$, up to names, and each plan has the same cost and leaves the fluents of $T$ with the same values;
\item \emph{order independence}: whenever an operation is applied in a reachable state, every sequence that executes the rules it activates, directly or through other rules, once per activation and only while an activation is pending, until none is pending, executes the same rules the same number of times and reaches the same state, except for synchronised values.
\end{itemize}

\noindent\textit{Conventions.} All updates of one step are evaluated on the state before the step. In one effect, at most one assignment to a fluent can apply in any state, and never together with an addition to it. A step \emph{reads} the fluents that its applicability condition, its guard, and the expressions and conditions of its updates use, and the target $\phi$ of every addition $\phi \mathrel{+}= t$; it \emph{writes} the fluents its updates change. In the definition of a synchronisation rule, ``any other step'' ranges over all operations and rules other than that rule.

\noindent\textit{Order independence in our benchmarks.} In the real frameworks, every operation activates at most one rule, and no rule activates another, so after an operation at most one rule executes and only one order exists. In the generated models, a swap activates at most one rule of its rule chain and, in the twins, its catalogue-sync rule; each chain rule activates at most the next one, and no chain rule reads or writes the source or the synchronised value of that rule. The orders after a swap therefore differ only in where the catalogue-sync rule executes, and all of them execute the same rules and reach the same state except for the synchronised value. For the semantic features, the exhaustive enumeration of Section~III-C of the paper found at most one pending rule at a time.

\section{The Encoded Task}
\setcounter{definition}{4}
\begin{definition}[Encoded Task]
$C(T)$ keeps every fluent of $T$ with its initial value and adds, for every rule $r$, a counter $p_r$ of pending activations and, if $r$ has a guard, a marker $s_r$; for every operation $a$, a counter of uses and a \emph{trigger marker} that $a$ was applied; and a cost counter. All start at zero or false. For a step $x$, \emph{recording} the activations of $x$ means, for every rule $r$ with $x \in \mathit{trigger}(r)$: if $\gamma(r)$ holds on the values after $x$ and, for a guarded $r$, $s_r$ is false, then set $s_r$ (for a guarded $r$) and set $p_r := 1$ if $r$ is deferrable, or $p_r := p_r + 1$ otherwise. Then:
\begin{itemize}[leftmargin=*,itemsep=1pt,topsep=2pt]
\item each operation $a$ becomes an action with precondition $\mathit{pre}(a)$, uses below $u(a)$, no excluded operation applied, and $p_r = 0$ for every immediate rule $r$; its effect applies $\delta(a)$, increases the uses, adds the weight of $a$ to the cost counter, marks $a$ as applied, and records the activations of $a$;
\item each rule $r$ becomes an action with precondition $p_r > 0$; its effect applies $\delta(r)$, except that a deferrable synchronisation rule has no effect, sets $p_r := 0$ if $r$ is deferrable and $p_r := p_r - 1$ otherwise, and records the activations of $r$;
\item the goal is $g$ together with $p_r = 0$ for every rule $r$, and the metric minimises the cost counter.
\end{itemize}
All updates of one action are evaluated on the state before it, as in the conventions of Section~S1; a guard evaluated on the values after $x$ is written over the state before $x$ by substituting the updates of $x$, with one conditional effect per combination of the conditions of conditional updates.
\end{definition}

\begin{lemma}
Along a plan of $C(T)$, for a deferrable rule $r$, $p_r = 1$ exactly when an activation of $r$ is pending; for every other rule, $p_r$ is the number of its pending activations; for a guarded rule, $s_r$ holds exactly when the rule has been activated.
\end{lemma}
\noindent\textit{Proof.} By induction over the steps: recording an activation sets $p_r := 1$ for a deferrable rule and adds one otherwise, exactly as a step adds activations in Definition~4; executing $r$ resets $p_r$ to $0$ for a deferrable rule, removing all its activations, and subtracts one otherwise; $s_r$ is set exactly when a guarded rule is activated, and blocks any later activation. \hfill$\square$

\noindent For a deferrable rule, $p_r$ is $1$ exactly when an activation of $r$ is pending; for every other rule, $p_r$ is the number of its pending activations (Definition~4). \textbf{NiCoRec}'s encoders use a marker instead of a counter for guarded and deferrable rules, whose counter $p_r$ never exceeds $1$ in $C(T)$, and let the action of a rule whose triggers are all operations also require that one of these operations has been applied, which holds whenever an activation of the rule is pending; neither changes the plans. No rule in our benchmarks is triggered both by an operation and by a rule.

\section{Proof of Theorem 1}
\begin{theorem}[Soundness]
Under both conditions, every plan $\pi$ of the encoded task, read as a sequence of steps, satisfies:
(i) $\pi$ is a valid repair plan (this needs only faithfulness);
(ii) $\alpha(\pi)$ is a valid repair;
(iii) $\pi$ ends in the same state as the framework run of $\alpha(\pi)$, except for synchronised values;
(iv) after each operation, $\pi$ executes the same immediate rules, with multiplicity, as the framework run.
\end{theorem}

\noindent\textit{Proof of Theorem~1.} By faithfulness, $\pi$ is, up to names, a plan of $C(T)$. Read as a repair plan, its steps reach states that differ from those of $C(T)$ only in synchronised values, which no condition, guard or update reads; we therefore argue on the repair plan. Let $\alpha(\pi) = \langle a_1, \ldots, a_m \rangle$, and let $\pi_j$ be the part of $\pi$ before $a_{j+1}$. We show by induction on $j$ that after $\pi_j$, and after $a_j$ and its rules in the framework run: the two states agree on every fluent except synchronised values; the same guarded rules have been activated; no activation of an immediate rule is pending in the plan; and every deferrable rule that the framework has executed since its last execution in the plan is pending in the plan.

For $j = 0$, both runs start in $\sigma_0$ with nothing pending. Now consider the operation $a_{j+1}$. Its applicability condition, guards and updates read no synchronised value, so it is applicable in both runs, has the same effect, and activates the same rules. The encoding makes the plan execute every immediate activation before $a_{j+2}$, or before the end of the plan if $j+1 = m$, once per activation. Deferrable executions in between write at most a synchronised value and trigger no rule, so they change nothing that an immediate rule reads or activates. Deleting the deferrable executions from this segment of the plan and appending one execution per deferrable activation of this operation gives a sequence that respects the activations, so by order independence, the immediate executions execute the same rules and reach the same state, except for synchronised values, as the framework run after $a_{j+1}$; in particular, they execute the same immediate rules and activate the same guarded and deferrable rules. A deferrable rule that the framework executes is therefore activated in the plan by the same step, and its activation stays pending until the plan executes the rule, which removes all its activations at once. All four respects therefore hold after $\pi_{j+1}$.

At the end, the goal requires that no activation is pending, so the two final states agree on every fluent except synchronised values. The plan reaches $g$, which reads no synchronised value, so the framework run does as well. The preconditions enforce applicability, limits and exclusions, so $\alpha(\pi)$ is a valid repair. Every rule action requires $p_r > 0$ (ordering), the goal requires $p_r = 0$ for every rule, and every operation requires it for every immediate rule (closure); since the counters follow the pending activations, $\pi$ is a valid repair plan.

\section{Proof of Theorem 2}
\begin{theorem}[Completeness]
Under faithfulness, for every valid repair $\alpha$ the encoded task has a plan $\pi$ with $\alpha(\pi) = \alpha$.
\end{theorem}

\textit{Proof of Theorem~2.} Let $\pi$ be the framework run of $\alpha$ written as a sequence of steps: each operation followed by the rule executions the framework performs, in the framework's order, except that an execution of a deferrable rule is left out if an earlier execution in $\pi$ has already consumed all its activations; such an execution changes at most a synchronised value. We show by induction over the steps of $\pi$ that each step is applicable in the encoded task and that, after it, the encoded state agrees with the framework state on every fluent except the synchronised values, and the counters $p_r$ follow the pending activations of $\pi$. This holds initially. An operation is applicable because its applicability condition reads no synchronised value, the framework applies it, its use counter is below $u(a)$ and no excluded operation has been applied, since $\alpha$ is valid, and no activation of an immediate rule is pending, since the framework executes immediate rules before the next operation. A rule execution is applicable because it follows an activation in the framework run, which the encoded task has recorded, since guards read no synchronised value. Each step has the same effect in both runs, except that deferrable synchronisation rules have no effect in the encoded task, and synchronised values are read by no step and not by $g$. After the last step no activation is pending and $g$ holds, so $\pi$ is a plan of $C(T)$ and, by faithfulness, of the encoded task.

\section{Why the Conditions Are Needed}
\noindent\textit{Deferring a rule that is not deferrable.} Let an operation $a$ trigger a rule $r$ with $\delta(r) = \{y \mathrel{+}= 1\}$, and let an operation $b$ set $y := 0$. The framework run of $\langle a, b\rangle$ ends with $y = 0$. A plan $a; b; r$ ends with $y = 1$. Definition~2 makes $r$ immediate, because $b$ writes $y$, so $C(T)$ forbids $b$ while $r$ is pending and the plan is not a plan of $C(T)$.

\noindent\textit{Order dependence.} Let an operation trigger two rules, $r_1$ with $\delta(r_1) = \{z := x\}$ and $r_2$ with $\delta(r_2) = \{x := 0\}$, and let $g$ read $z$. Executing $r_1$ first gives $z$ the old value of $x$; executing $r_2$ first gives $z = 0$. A plan may choose the order that reaches $g$ while the framework uses the other, so Theorem~1 needs order independence. None of our benchmarks has such a pair (Section~S1).